\documentclass[manyauthors,nocleardouble,COMPASS]{cernphprep}
\usepackage{amsmath,amssymb}
\usepackage{graphicx}
\usepackage{xspace}
\usepackage{siunitx}
\usepackage[normalem]{ulem}

\usepackage[Symbol]{upgreek} 
\newcommand{\angPhi}{\ensuremath{\varPhi}}
\newcommand{\angphi}{\ensuremath{\phi}}
\newcommand{\angTheta}{\ensuremath{\varTheta}}
\newcommand{\Pphi}{\ensuremath{\upphi}}
\newcommand{\Prho}{\ensuremath{\uprho}}
\newcommand{\Pomega}{\ensuremath{\upomega}}
\newcommand{\PK}{\ensuremath{\mathrm{K}}}
\newcommand{\Pmu}{\ensuremath{\upmu}}
\newcommand{\Pp}{\ensuremath{\mathrm{p}}}
\newcommand{\PN}{\ensuremath{\mathrm{N}}}
\newcommand{\PV}{\ensuremath{\mathrm{V}}}
\newcommand{\Pgamma}{\ensuremath{\upgamma}}
\newcommand{\PTtphi}{\ensuremath{P^2_{\upphi T}}}

\usepackage{pbox}
\usepackage{dcolumn}
\usepackage{bigstrut}
\usepackage{soul}
\usepackage{lineno, xcolor}
\usepackage{balance}
\usepackage{lastpage}

\usepackage[section]{placeins}
\usepackage{orcidlink}
\usepackage{tikz}
\usepackage{hyperref}
\hypersetup{
    colorlinks,
    citecolor=blue,
    filecolor=blue,
    linkcolor=blue,
    urlcolor=blue
}
\begin{document}

\begin{titlepage}

\PHnumber{2026-338}
\PHdate{\today}  

\title{Spin density matrix elements in exclusive $\Pphi$-meson muoproduction at COMPASS}

\date{}
\Collaboration{The COMPASS Collaboration}
\ShortAuthor{The COMPASS Collaboration}

\begin{abstract}
The first complete measurement of all spin density matrix elements (SDMEs) in
exclusive $\Pphi$-meson muoproduction on the proton is presented. The analysis
is based on data collected by the COMPASS experiment in 2016 with a 160~GeV/$c$
polarised muon beam incident on an unpolarised liquid-hydrogen target.  The
SDMEs are obtained from the three-dimensional angular distribution of the decay
kaons using an unbinned maximum-likelihood method, including acceptance and
residual-background corrections. The results show the dominance of
helicity-conserving transitions, accompanied by significant violation of
$s$-channel helicity conservation.  In particular, a non-zero $r^5_{00}$ is
observed with a significance exceeding five standard deviations, providing
strong evidence for a non-vanishing helicity-flip contribution.
Unnatural-parity exchange is found to be strongly suppressed relative to
natural-parity exchange. This behaviour is consistent with the predominantly
hidden-strangeness structure of the $\Pphi$ meson, for which non-strange
light-meson exchange contributions are expected to be suppressed. The results
are compared with previous measurements of exclusive $\Prho^0$ and $\Pomega$
production, providing insight into helicity dynamics and natural- versus
unnatural-parity exchange in exclusive vector-meson production across different
kinematic regimes.
\end{abstract}

\vspace{2cm}

\vfill
\Submitted{(to be submitted to PRL)}

\end{titlepage}

{
\pagestyle{empty}
\center{\textbf{The COMPASS Collaboration}}

\vspace{10pt}
\begin{flushleft}
G.~D.~Alexeev$^\textrm{{\footnotesize \hyperlink{hl:dubna}{28}}}$\orcidlink{0009-0007-0196-8178},
M.~G.~Alexeev$^\textrm{{\footnotesize \hyperlink{hl:turin_u}{20},\hyperlink{hl:turin_i}{19}}}$\orcidlink{0000-0002-7306-8255},
C.~Alice$^\textrm{{\footnotesize \hyperlink{hl:turin_u}{20},\hyperlink{hl:turin_i}{19}}}$\orcidlink{0000-0001-6297-9857},
A.~Amoroso$^\textrm{{\footnotesize \hyperlink{hl:turin_u}{20},\hyperlink{hl:turin_i}{19}}}$\orcidlink{0000-0002-3095-8610},
V.~Andrieux$^\textrm{{\footnotesize \hyperlink{hl:illinois}{33}}}$\orcidlink{0000-0001-9957-9910},
V.~Anosov$^\textrm{{\footnotesize \hyperlink{hl:dubna}{28}}}$\orcidlink{0009-0003-3595-9561},
K.~Augsten$^\textrm{{\footnotesize \hyperlink{hl:praguectu}{4}, \hyperlink{hl:*}{*}}}$\orcidlink{0000-0001-8324-0576},
W.~Augustyniak$^\textrm{{\footnotesize \hyperlink{hl:warsaw}{23}, \hyperlink{hl:*}{*}}}$,
C.~D.~R.~Azevedo$^\textrm{{\footnotesize \hyperlink{hl:aveiro}{26}}}$\orcidlink{0000-0002-0012-9918},
B.~Badelek$^\textrm{{\footnotesize \hyperlink{hl:warsawu}{25}}}$\orcidlink{0000-0002-4082-1466},
R.~Beck$^\textrm{{\footnotesize \hyperlink{hl:bonniskp}{8}}}$,
J.~Beckers$^\textrm{{\footnotesize \hyperlink{hl:munichtu}{12}}}$\orcidlink{0009-0009-7186-255X},
Y.~Bedfer$^\textrm{{\footnotesize \hyperlink{hl:saclay}{6}}}$\orcidlink{0000-0002-5198-1852},
V.~Benesova$^\textrm{{\footnotesize \hyperlink{hl:praguecu}{5}}}$\orcidlink{0009-0003-4051-1542},
J.~Bernhard$^\textrm{{\footnotesize \hyperlink{hl:cern}{30}}}$\orcidlink{0000-0001-9256-971X},
F.~Bradamante$^\textrm{{\footnotesize \hyperlink{hl:triest_i}{17}}}$\orcidlink{0000-0001-6136-376X},
A.~Bressan$^\textrm{{\footnotesize \hyperlink{hl:triest_u}{18},\hyperlink{hl:triest_i}{17}, \hyperlink{hl:*}{*}}}$\orcidlink{0000-0002-3718-6377},
W.-C.~Chang$^\textrm{{\footnotesize \hyperlink{hl:taipei}{31}}}$\orcidlink{0000-0002-1695-7830},
C.~Chatterjee$^\textrm{{\footnotesize \hyperlink{hl:triest_i}{17}, \hyperlink{hl:a}{a}}}$\orcidlink{0000-0001-7784-3792},
M.~Chiosso$^\textrm{{\footnotesize \hyperlink{hl:turin_u}{20},\hyperlink{hl:turin_i}{19}}}$\orcidlink{0000-0001-6994-8551},
S.-U.~Chung$^\textrm{{\footnotesize \hyperlink{hl:munichtu}{12},\hyperlink{hl:k}{k}, \hyperlink{hl:k1}{k1}}}$,
A.~Cicuttin$^\textrm{{\footnotesize \hyperlink{hl:triest_i}{17},\hyperlink{hl:triest_a}{16}}}$\orcidlink{0000-0002-3645-9791},
M.~L.~Crespo$^\textrm{{\footnotesize \hyperlink{hl:triest_i}{17},\hyperlink{hl:triest_a}{16}}}$\orcidlink{0000-0002-5483-3388}
% ...

\vspace{10pt}
\hypertarget{hl:aanl}{$^\textrm{{\footnotesize 1}}$\footnotesize~A.I. Alikhanyan National Science Laboratory, 2 Alikhanyan Br. Street, 0036, Yerevan, Armenia$^\textrm{{\tiny\hyperlink{hl:A}{A}}}$\\}
\hypertarget{hl:brno}{$^\textrm{{\footnotesize 2}}$\footnotesize~Institute of Scientific Instruments of the CAS, 61264 Brno, Czech Republic$^\textrm{{\tiny\hyperlink{hl:B}{B}}}$\\}
\hypertarget{hl:liberec}{$^\textrm{{\footnotesize 3}}$\footnotesize~Technical University in Liberec, 46117 Liberec, Czech Republic$^\textrm{{\tiny\hyperlink{hl:B}{B}}}$\\}
\hypertarget{hl:praguectu}{$^\textrm{{\footnotesize 4}}$\footnotesize~Czech Technical University in Prague, 16636 Prague, Czech Republic$^\textrm{{\tiny\hyperlink{hl:B}{B}}}$\\}
\hypertarget{hl:praguecu}{$^\textrm{{\footnotesize 5}}$\footnotesize~Charles University, Faculty of Mathematics and Physics, 12116 Prague, Czech Republic$^\textrm{{\tiny\hyperlink{hl:B}{B}}}$\\}
\hypertarget{hl:saclay}{$^\textrm{{\footnotesize 6}}$\footnotesize~IRFU, CEA, Universit\'e Paris-Saclay, 91191 Gif-sur-Yvette, France\\}
\hypertarget{hl:bochum}{$^\textrm{{\footnotesize 7}}$\footnotesize~Universit\"at Bochum, Institut f\"ur Experimentalphysik, 44780 Bochum, Germany$^\textrm{{\tiny\hyperlink{hl:C}{C}}}$\\}
\hypertarget{hl:bonniskp}{$^\textrm{{\footnotesize 8}}$\footnotesize~Universit\"at Bonn, Helmholtz-Institut f\"ur  Strahlen- und Kernphysik, 53115 Bonn, Germany$^\textrm{{\tiny\hyperlink{hl:C}{C}}}$\\}
\hypertarget{hl:bonnpi}{$^\textrm{{\footnotesize 9}}$\footnotesize~Universit\"at Bonn, Physikalisches Institut, 53115 Bonn, Germany$^\textrm{{\tiny\hyperlink{hl:C}{C}}}$\\}
\hypertarget{hl:freiburg}{$^\textrm{{\footnotesize 10}}$\footnotesize~Universit\"at Freiburg, Physikalisches Institut, 79104 Freiburg, Germany$^\textrm{{\tiny\hyperlink{hl:C}{C}}}$\\}
\hypertarget{hl:mainz}{$^\textrm{{\footnotesize 11}}$\footnotesize~Universit\"at Mainz, Institut f\"ur Kernphysik, 55099 Mainz, Germany$^\textrm{{\tiny\hyperlink{hl:C}{C}}}$\\}
\hypertarget{hl:munichtu}{$^\textrm{{\footnotesize 12}}$\footnotesize~Technische Universit\"at M\"unchen, Physik Dept., 85748 Garching, Germany$^\textrm{{\tiny\hyperlink{hl:C}{C}}}$\\}
\hypertarget{hl:munichuni}{$^\textrm{{\footnotesize 13}}$\footnotesize~Ludwig-Maximilians-Universit\"at, 80539 M\"unchen, Germany\\}
\hypertarget{hl:calcutta}{$^\textrm{{\footnotesize 14}}$\footnotesize~Matrivani Institute of Experimental Research \& Education, Calcutta-700 030, India$^\textrm{{\tiny\hyperlink{hl:D}{D}}}$\\}
\hypertarget{hl:telaviv}{$^\textrm{{\footnotesize 15}}$\footnotesize~Tel Aviv University, School of Physics and Astronomy, 69978 Tel Aviv, Israel$^\textrm{{\tiny\hyperlink{hl:E}{E}}}$\\}
\hypertarget{hl:triest_a}{$^\textrm{{\footnotesize 16}}$\footnotesize~Abdus Salam ICTP, 34151 Trieste, Italy\\}
\hypertarget{hl:triest_i}{$^\textrm{{\footnotesize 17}}$\footnotesize~Trieste Section of INFN, 34127 Trieste, Italy\\}
\hypertarget{hl:triest_u}{$^\textrm{{\footnotesize 18}}$\footnotesize~University of Trieste, Dept.\ of Physics, 34127 Trieste, Italy\\}
\hypertarget{hl:turin_i}{$^\textrm{{\footnotesize 19}}$\footnotesize~Torino Section of INFN, 10125 Torino, Italy\\}
\hypertarget{hl:turin_u}{$^\textrm{{\footnotesize 20}}$\footnotesize~University of Torino, Dept.\ of Physics, 10125 Torino, Italy\\}
\hypertarget{hl:miyazaki}{$^\textrm{{\footnotesize 21}}$\footnotesize~University of Miyazaki, Miyazaki 889-2192, Japan$^\textrm{{\tiny\hyperlink{hl:F}{F}}}$\\}
\hypertarget{hl:yamagata}{$^\textrm{{\footnotesize 22}}$\footnotesize~Yamagata University, Yamagata 992-8510, Japan$^\textrm{{\tiny\hyperlink{hl:F}{F}}}$\\}
\hypertarget{hl:warsaw}{$^\textrm{{\footnotesize 23}}$\footnotesize~National Centre for Nuclear Research, 02-093 Warsaw, Poland$^\textrm{{\tiny\hyperlink{hl:G}{G}}}$\\}
\hypertarget{hl:warsawtu}{$^\textrm{{\footnotesize 24}}$\footnotesize~Warsaw University of Technology, Institute of Radioelectronics, 00-665 Warsaw, Poland$^\textrm{{\tiny\hyperlink{hl:G}{G}}}$\\}
\hypertarget{hl:warsawu}{$^\textrm{{\footnotesize 25}}$\footnotesize~University of Warsaw, Faculty of Physics, 02-093 Warsaw, Poland$^\textrm{{\tiny\hyperlink{hl:G}{G}}}$\\}
\hypertarget{hl:aveiro}{$^\textrm{{\footnotesize 26}}$\footnotesize~University of Aveiro, I3N, Dept. of Physics, 3810-193 Aveiro, Portugal$^\textrm{{\tiny\hyperlink{hl:H}{H}}}$\\}
\hypertarget{hl:lisbon}{$^\textrm{{\footnotesize 27}}$\footnotesize~LIP, 1649-003 Lisbon, Portugal$^\textrm{{\tiny\hyperlink{hl:H}{H}}}$\\}
\hypertarget{hl:dubna}{$^\textrm{{\footnotesize 28}}$\footnotesize~Affiliated with an international laboratory covered by a cooperation agreement with CERN\\}
\hypertarget{hl:russia}{$^\textrm{{\footnotesize 29}}$\footnotesize~Affiliated with an institute formerly covered by a cooperation agreement with CERN\\}
\hypertarget{hl:cern}{$^\textrm{{\footnotesize 30}}$\footnotesize~CERN, 1211 Geneva 23, Switzerland\\}
\hypertarget{hl:taipei}{$^\textrm{{\footnotesize 31}}$\footnotesize~Academia Sinica, Institute of Physics, Taipei 11529, Taiwan$^\textrm{{\tiny\hyperlink{hl:I}{I}}}$\\}
\hypertarget{hl:taipeincu}{$^\textrm{{\footnotesize 32}}$\footnotesize~Center for High Energy and High Field Physics and Dept.\ of Physics, National Central University, 300 Zhongda Rd., Zhongli 320317, Taiwan$^\textrm{{\tiny\hyperlink{hl:I}{I}}}$\\}
\hypertarget{hl:illinois}{$^\textrm{{\footnotesize 33}}$\footnotesize~University of Illinois at Urbana-Champaign, Dept.\ of Physics, Urbana, IL 61801-3080, USA$^\textrm{{\tiny\hyperlink{hl:J}{J}}}$\\}

\vspace{10pt}
\hypertarget{hl:*}{$^\textrm{{\footnotesize *}}$\footnotesize~Corresponding author\\}
\hypertarget{hl:a}{$^\textrm{{\footnotesize a}}$\footnotesize~Supported by the European Union’s Horizon 2020 research and innovation programme under grant agreement STRONG–2020 - No 824093\\}
\hypertarget{hl:b}{$^\textrm{{\footnotesize b}}$\footnotesize~Retired from Ludwig-Maximilians-Universit\"at, 80539 M\"unchen, Germany\\}
\hypertarget{hl:b1}{$^\textrm{{\footnotesize b1}}$\footnotesize~Supported by the DFG cluster of excellence `Origin and Structure of the Universe' (www.universe-cluster.de) (Germany)\\}
\hypertarget{hl:c}{$^\textrm{{\footnotesize c}}$\footnotesize~Also at ORIGINS Excellence Cluster, 85748 Garching, Germany\\}
\hypertarget{hl:d}{$^\textrm{{\footnotesize d}}$\footnotesize~Also at Institut f\"ur Theoretische Physik, Universit\"at T\"ubingen, 72076 T\"ubingen, Germany\\}
\hypertarget{hl:e}{$^\textrm{{\footnotesize e}}$\footnotesize~Supported by the Max Planck Institute for Physics, 85748 Garching, Germany\\}
\hypertarget{hl:f}{$^\textrm{{\footnotesize f}}$\footnotesize~Present address: NISER, Centre for Medical and Radiation Physics, Bubaneswar, India\\}
\hypertarget{hl:g}{$^\textrm{{\footnotesize g}}$\footnotesize~Also at University of Eastern Piedmont, 15100 Alessandria, Italy\\}
\hypertarget{hl:g1}{$^\textrm{{\footnotesize g1}}$\footnotesize~Supported by the Funds for Research 2019-22 of the University of Eastern Piedmont\\}
\hypertarget{hl:h}{$^\textrm{{\footnotesize h}}$\footnotesize~Also at INFN TIFPA, 38123 Trento, Italy\\}
\hypertarget{hl:h1}{$^\textrm{{\footnotesize h1}}$\footnotesize~Also at Università di Trento, 38123 Trento, Italy\\}
\hypertarget{hl:i}{$^\textrm{{\footnotesize i}}$\footnotesize~Also at Chubu University, Kasugai, Aichi 487-8501, Japan\\}
\hypertarget{hl:j}{$^\textrm{{\footnotesize j}}$\footnotesize~Also at KEK, 1-1 Oho, Tsukuba, Ibaraki 305-0801, Japan\\}
\hypertarget{hl:k}{$^\textrm{{\footnotesize k}}$\footnotesize~Also at Dept.\ of Physics, Pusan National University, Busan 609-735, Republic of Korea\\}
\hypertarget{hl:k1}{$^\textrm{{\footnotesize k1}}$\footnotesize~Also at Physics Dept., Brookhaven National Laboratory, Upton, NY 11973, USA\\}
\hypertarget{hl:l}{$^\textrm{{\footnotesize l}}$\footnotesize~Also at Fairmont State University, Department of Natural Sciences, 1201 Locust Ave, Fairmont, West Virginia 26554, USA\\}
\hypertarget{hl:m}{$^\textrm{{\footnotesize m}}$\footnotesize~Also at Dept.\ of Physics, National Kaohsiung Normal University, Kaohsiung County 824, Taiwan\\}
\hypertarget{hl:n}{$^\textrm{{\footnotesize n}}$\footnotesize~Also at RIKEN Nishina Center for Accelerator-Based Science, Wako, Saitama 351-0198, Japan\\}

\hypertarget{hl:$\dagger$}{$^\textrm{{\footnotesize $\dagger$}}$\footnotesize~Deceased\\}

\vspace{10pt}
\hypertarget{hl:A}{$^\textrm{{\tiny A}}$\footnotesize~Supported by the Higher Education and Science Committee of the Republic of Armenia (Armenia)\\}
\hypertarget{hl:B}{$^\textrm{{\tiny B}}$\footnotesize~Supported by MEYS, Grants LM2023040, LM2018104, LTT17018 and GAUK60121, CZ.02.01.01/00/22\_008/0004632 "FORTE", co-funded by the EU and Charles University Grant PRIMUS/22/SCI/017 (Czech Republic)\\}
\hypertarget{hl:C}{$^\textrm{{\tiny C}}$\footnotesize~Supported by BMBF - Bundesministerium f\"ur Bildung und Forschung (Germany)\\}
\hypertarget{hl:D}{$^\textrm{{\tiny D}}$\footnotesize~Supported by B. Sen fund (India)\\}
\hypertarget{hl:E}{$^\textrm{{\tiny E}}$\footnotesize~Supported by the Israel Academy of Sciences and Humanities (Israel)\\}
\hypertarget{hl:F}{$^\textrm{{\tiny F}}$\footnotesize~Supported by MEXT and JSPS, Grants 18002006, 20540299, 18540281 and 26247032, the Daiko and Yamada Foundations (Japan)\\}
\hypertarget{hl:G}{$^\textrm{{\tiny G}}$\footnotesize~Supported by NCN, Grant 2020/37/B/ST2/01547 (Poland)\\}
\hypertarget{hl:H}{$^\textrm{{\tiny H}}$\footnotesize~Supported by FCT, Grants DOI 10.54499/CERN/FIS-PAR/0022/2019 and DOI 10.54499/CERN/FIS-PAR/0016/2021 (Portugal)\\}
\hypertarget{hl:I}{$^\textrm{{\tiny I}}$\footnotesize~Supported by the Ministry of Science and Technology (Taiwan)\\}
\hypertarget{hl:J}{$^\textrm{{\tiny J}}$\footnotesize~Supported by the National Science Foundation, Grant no. PHY-1506416 (USA)\\}

\end{flushleft}

\clearpage
}
\clearpage

\setcounter{page}{1}

Hard exclusive vector-meson production in lepton--nucleon scattering provides
access to the helicity structure of the reaction mechanism and, in the hard
exclusive regime, to the three-dimensional parton structure of the
nucleon~\cite{Ji:1996ek,Collins:1996fb}. This regime is characterised by large
photon virtuality $Q^2$, sufficiently large photon--nucleon centre-of-mass
energy, and small squared four-momentum transfer $|t|$. In this limit, the
production of longitudinally polarised vector-mesons by longitudinal virtual
photons can be described in terms of generalised parton distributions (GPDs),
which encode correlations between the longitudinal momentum and transverse
spatial distributions of partons in the
nucleon~\cite{Collins:1996fb,Diehl:2003ny}.  However, contributions from
transversely polarised photons and helicity-flip transitions can also be
important. They provide complementary information on amplitude interference,
violations of $s$-channel helicity conservation (SCHC), and the role of natural-
versus unnatural-parity exchange
mechanisms~\cite{Goloskokov:2007nt,Goloskokov:2011rd}.

Exclusive vector-meson (\textrm{V}) production is described by helicity
amplitudes for the virtual process $\Pgamma^*\PN \to
\textrm{V}\PN'$~\cite{Schilling:1973ag}. The spin density matrix elements
(SDMEs) are bilinear combinations of these amplitudes and are accessed
experimentally through the angular distribution of the vector-meson decay
products. They are therefore directly sensitive to the relative strengths and
phases of the helicity amplitudes and provide a compact experimental description
of the spin dynamics of exclusive vector-meson production.  In particular, SDMEs
allow one to test SCHC, constrain helicity-flip transitions, and study the
relative importance of natural-parity-exchange (NPE) and
unnatural-parity-exchange (UPE)
mechanisms~\cite{Schilling:1973ag,Schilling:1969um}.

The $\Pphi$ meson is of particular interest because of its predominantly
hidden-strangeness $\mathrm{s\bar{s}}$ structure. In addition, the radiative
transition width to a pseudo-scalar meson from a $\Pphi$ meson is only about 1\%
of that from a $\Pomega$ meson~\cite{Durso:1987eg}.  So the exclusive $\Pphi$
leptoproduction on a proton is expected to be dominated by diffractive
mechanisms, i.e. predominantly natural-parity-exchange. This is in contrast with
the $\Pomega$ leptoproduction, where pion-pole exchange plays an important role.

At high energies and small momentum transfer, helicity-conserving transitions
are expected to dominate, so that SCHC should hold to a good
approximation. Nevertheless, small helicity-flip contributions may arise from
transverse-photon transitions, finite-$Q^2$ effects, and higher-twist
contributions. Deviations from SCHC, observed through non-zero helicity-flip
SDMEs or through violations of SCHC relations among SDMEs, provide sensitive
probes of the underlying reaction
mechanism~\cite{Schilling:1973ag,Goloskokov:2007nt}.

The COMPASS experiment~\cite{COMPASS:2007rjf} has previously measured SDMEs in
exclusive $\Prho^{0}$ and $\Pomega$
muoproduction~\cite{COMPASS:2022xig,COMPASS:2020zre}. Those measurements showed
a broadly similar hierarchy, with dominant helicity-conserving transitions and
suppressed helicity-flip contributions, but also clear meson-dependent
differences. In particular, sizeable UPE contributions were observed in the
$\Pomega$ channel, while they were found to be much smaller in $\Prho^{0}$
production. A measurement of $\Pphi$ SDMEs therefore enables an important
comparison among light vector mesons with different quark content and exchange
mechanisms.

Earlier measurements of SDMEs in exclusive $\Pphi$ electroproduction were
published by H1 and ZEUS at HERA~\cite{H1:2009cml,ZEUS:2005bhf}, while HERMES
presented preliminary results for lower
energies~\cite{Augustyniak:2008gd}. These measurements generally support the
dominance of helicity-conserving transitions, although indications of SCHC
violation have also been reported.

This paper presents the extraction of SDMEs for exclusive $\Pphi$-meson
production from COMPASS.  The present measurement provides the first full
journal publication of all 23 SDMEs in exclusive $\Pphi$ leptoproduction,
including the eight beam-polarisation-dependent elements. Performed at
intermediate photon-nucleon centre-of-mass energies, it completes the
corresponding COMPASS measurements of exclusive $\Prho^0$ and $\Pomega$
production~\cite{COMPASS:2022xig,COMPASS:2020zre}. Together, these measurements
enable a comparison of helicity dynamics and natural- versus unnatural-parity
exchange among the three light vector mesons within the same experimental
framework.

\begin{figure}[h!]
  \centering
  \includegraphics[width=0.7\linewidth]{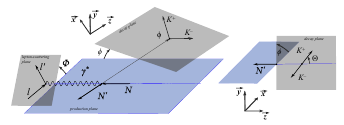}
  \caption{
  Definition of the angular variables used in the SDME extraction. The azimuthal
angle $\angPhi$ is defined between the lepton-scattering plane and the
vector-meson production plane. The decay angles $\angphi$ and $\angTheta$ describe
the direction of the $\PK^+$ in the $\Pphi$-meson rest frame, following the
Schilling-Wolf convention~\cite{Schilling:1973ag}.
  }
  \label{fig:phi-planes}
\end{figure}

The SDMEs for exclusive vector-meson production are constructed from products of
helicity amplitudes and their complex conjugates for the process $\Pgamma^* \PN
\to \PV \PN'$, normalised to the total virtual-photon absorption cross
section~\cite{Schilling:1973ag}. They are denoted as
$r^{\alpha}_{\lambda\lambda'}$, where indices $\lambda,\lambda'$ are meson
helicities and $\alpha$ is the virtual-photon polarization
label~\cite{Schilling:1973ag}. In this analysis the full set of 23 SDMEs is
extracted from the angular distribution of the vector-meson decay products,
using the Schilling-Wolf convention for the angles $\angPhi$, $\angphi$, and
$\angTheta$, as illustrated in Fig.~\ref{fig:phi-planes}.

In the limit of SCHC, the vector meson preserves the helicity of the virtual
photon, $\lambda_{\PV}=\lambda_{\Pgamma^{*}}$, and SDMEs associated with
helicity-flip transitions are expected to be small.

The SDMEs are conventionally grouped according to their dominant helicity
structure. Classes A and B correspond to helicity-conserving amplitudes and
their interference, while classes C-E are sensitive to single- and
double-helicity-flip transitions and therefore provide tests of SCHC violation.

For a longitudinally polarised lepton beam and an unpolarised target, the full
angular distribution can be written as:
\small
\begin{equation}
\mathcal{W}^{U+L}(\angPhi,\angphi,\cos\angTheta)
=
\mathcal{W}^{U}(\angPhi,\angphi,\cos\angTheta)
+
P_b\,\mathcal{W}^{L}(\angPhi,\angphi,\cos\angTheta),
\end{equation}
\normalsize
where $P_b$ is the beam polarisation. In the Schilling-Wolf
formalism~\cite{Schilling:1973ag}, the beam-spin polarisation independent
(unpolarised) part of the angular distribution contains 15 SDMEs:
\small
\begin{eqnarray}
&&\hspace{-1.5cm}\mathcal{W}^{U}(\angPhi,\angphi,\cos{\angTheta}) =\\
&&\hspace{-1.0cm}\frac{3} {8 \pi^{2}} \Bigg[
         \frac{1}{2} (1 - r^{04}_{00}) + \frac{1}{2} (3 r^{04}_{00}-1) \cos^2{\angTheta} \nonumber \\
&&\hspace{-1.0cm}-\sqrt{2} \mathrm{Re} \{ r^{04}_{10} \} \sin 2\angTheta
\cos \angphi
- r^{04}_{1-1}  \sin ^{2} \angTheta\cos 2 \angphi
\nonumber \\
&&\hspace{-1.0cm} -\epsilon \cos 2 \angPhi \Big( r^{1}_{11} \sin ^{2} \angTheta  + r^{1}_{00} \cos^{2}{\angTheta}
\nonumber \\
&&\hspace{0.0cm}  - \sqrt{ 2}  \mathrm{Re} \{r^{1}_{10}\} \sin 2  \angTheta  \cos  \angphi
   - r^{1}_{1-1} \sin ^{2} \angTheta \cos 2 \angphi   \Big)
\nonumber  \\
&&\hspace{-1.0cm} -\epsilon \sin 2 \angPhi \Big( \sqrt{2} \mathrm{Im} \{r^{2}_{10}\} \sin 2 \angTheta \sin \angphi
 +\mathrm{Im} \{ r^{2}_{1-1} \} \sin ^{2} \angTheta \sin 2 \angphi  \Big)
\nonumber \\
&&\hspace{-1.0cm} +\sqrt{ 2 \epsilon (1+ \epsilon)}  \cos \angPhi
\Big(  r^{5}_{11} \sin ^2 {\angTheta} +
 r^{5}_{00} \cos ^{2} \angTheta
\nonumber \\
&&\hspace{0.8cm} - \sqrt{2} \mathrm{Re} \{r^{5}_{10}\} \sin 2 \angTheta \cos \angphi
 - r^{5}_{1-1} \sin ^{2} \angTheta \cos 2 \angphi  \Big)
\nonumber \\
&&\hspace{-1.0cm} +\sqrt{ 2 \epsilon (1+ \epsilon)}  \sin \angPhi
\Big( \sqrt{ 2} \mathrm{Im} \{ r^{6}_{10} \} \sin 2 \angTheta \sin \angphi
\nonumber \\
&&\hspace{0.8cm} + \mathrm{Im} \{r^{6}_{1-1} \} \sin ^{2} \angTheta \sin 2 \angphi \Big) \Bigg].\nonumber
\label{eq:WU}
\end{eqnarray}
\normalsize
The beam-polarisation-dependent part contains 8 additional SDMEs:
\small
\begin{eqnarray}
&&\hspace{-1.5cm}\mathcal{W}^{L}(\angPhi,\angphi,\cos \angTheta) = \\
&&\hspace{-1.0cm}\frac{3}{8 \pi^{2}}  \Bigg[
  \sqrt{ 1 - \epsilon ^{2} }  \Big(  \sqrt{ 2}  \mathrm{Im} \{ r^{3}_{10} \}
  \sin 2 \angTheta \sin \angphi
\nonumber  \\
&&\hspace{-1.0cm} +   \mathrm{Im} \{ r^{3}_{1-1}\} \sin ^{2} \angTheta \sin 2 \angphi  \Big)
\nonumber  \\
&&\hspace{-1.0cm} + \sqrt{ 2 \epsilon (1 - \epsilon)} \cos \angPhi
\Big( \sqrt{2} \mathrm{Im} \{r^{7}_{10}\} \sin 2 \angTheta \sin \angphi
\nonumber  \\
&&\hspace{0.8cm} +  \mathrm{Im} \{ r^{7}_{1-1} \}  \sin ^{2} \angTheta \sin 2 \angphi   \Big)
\nonumber \\
&&\hspace{-1.0cm} + \sqrt{ 2 \epsilon (1 - \epsilon)} \sin \angPhi
\Big( r^{8}_{11} \sin ^{2} \angTheta + r^{8}_{00} \cos ^{2}
\angTheta
\nonumber  \\
&&\hspace{0.8cm} -  \sqrt{2} \mathrm{Re}\{ r^{8}_{10}\} \sin 2 \angTheta \cos \angphi
 - r^{8}_{1-1} \sin ^{2} \angTheta \cos 2\angphi \Big)  \Bigg]. \nonumber
\label{eq:WL}
\end{eqnarray}
\normalsize
The virtual-photon polarisation parameter $\epsilon$ is given by
\small
\begin{equation}
\epsilon =
\frac{1-y-\frac{1}{4}y^2\gamma^2}
     {1-y+\frac{1}{2}y^2+\frac{1}{4}y^2\gamma^2},
\qquad
\gamma^2=\frac{4M_{\Pp}^2x_{\rm Bj}^2}{Q^2},
\end{equation}
\normalsize
where $y$ is the fractional energy of the virtual photon, $x_{\rm Bj}$ is the
Bjorken scaling variable, and $M_{\Pp}$ is the proton mass.

The data were collected in 2016 with the COMPASS experiment at the CERN SPS. A
naturally polarised 160~GeV/$c$ muon beam from the M2 beam line was scattered
off an unpolarised 2.5\,m long liquid-hydrogen target. A detailed description of
the setup can be found in
Refs.~\cite{COMPASS:2007rjf,COMPASS:2015abc,COMPASS:2024hvm}.  The beam
polarisation, originating from the parity-violating decay of the parent pions
and kaons, was about $\mp(80\pm4)\%$ for
$\Pmu^\pm$~\cite{COMPASS:2007rjf,SpinMuonSMC:1993coa}. Data taken with both
$\Pmu^+$ and $\Pmu^-$ beams are combined in the final result. The COMPASS
spectrometer is a two-stage forward magnetic spectrometer optimised for the
detection and momentum reconstruction of charged particles over a wide kinematic
range. It is equipped with high-resolution tracking detectors, electromagnetic
and hadron calorimeters, and particle-identification systems. Scattered muons
were identified along the spectrometer by dedicated muon filters and tracking
detectors. The large geometrical acceptance and excellent momentum resolution of
the spectrometer make it well suited for the measurement of exclusive
vector-meson production and the extraction of SDMEs over a broad kinematic
range.

The $\Pphi$ meson is reconstructed through the exclusive reaction
\begin{equation}
\Pmu \Pp \to \Pmu' \Pp' \Pphi, \qquad \Pphi \to \PK^+\PK^- ,
\end{equation}
where the decay channel has a branching fraction
$\mathcal{B}=50.1\%$~\cite{ParticleDataGroup:2026mpi}.  A candidate event is
selected by requiring a reconstructed primary vertex with one incoming and one
outgoing muon and two oppositely charged hadron tracks. The two hadrons are
assumed to be kaons. Standard COMPASS requirements on track quality, vertex
position, beam reconstruction and muon identification are applied in order to
ensure a clean and well-reconstructed event topology. The narrow natural width
of the $\Pphi$ meson together with the clean two-body decay topology $\Pphi \to
\PK^+\PK^-$ provides a particularly clean experimental signature with relatively
small background contributions, e.g. compared to multi-body vector-meson decays,
see Fig.~\ref{fig:mkk} below.

The kinematic range is defined by
\begin{align}
&1~({\rm GeV}/c)^2 < Q^2 < 10~({\rm GeV}/c)^2, \\
&0.1 < y < 0.9, \\
&5~{\rm GeV}/c^2 < W < 17~{\rm GeV}/c^2
\end{align}
\begin{equation}
0.01~({\rm GeV}/c)^2<P_{\Pphi T}^2 <0.50~({\rm GeV}/c)^2,\, P_{\Pphi}>15~{\rm GeV}/c,
\end{equation}
and
\begin{equation}
1.00~{\rm GeV}/c^2<M_{\PK^+\PK^-}<1.04~{\rm GeV}/c^2.
\end{equation}
The lower cut on $Q^2$ and $W$ select the deep inelastic scattering regime. In
addition the lower $Q^2$ cut suppresses contributions from quasi-real
photoproduction, while the $W$ selection suppresses the nucleon-resonance
region. The upper $Q^2$ and $W$ cuts avoid the statistically limited tails.  The
range in $y$ removes regions where the scattered-muon reconstruction and the
corrections for radiative effects become less reliable. The cut on $\PTtphi$
removes events with very small transverse momentum, where the resolution and
angular reconstruction are less stable, and suppresses non-exclusive background
at large transverse momentum.
\begin{figure}[h]
  \centering
  \includegraphics[width=0.55\linewidth]{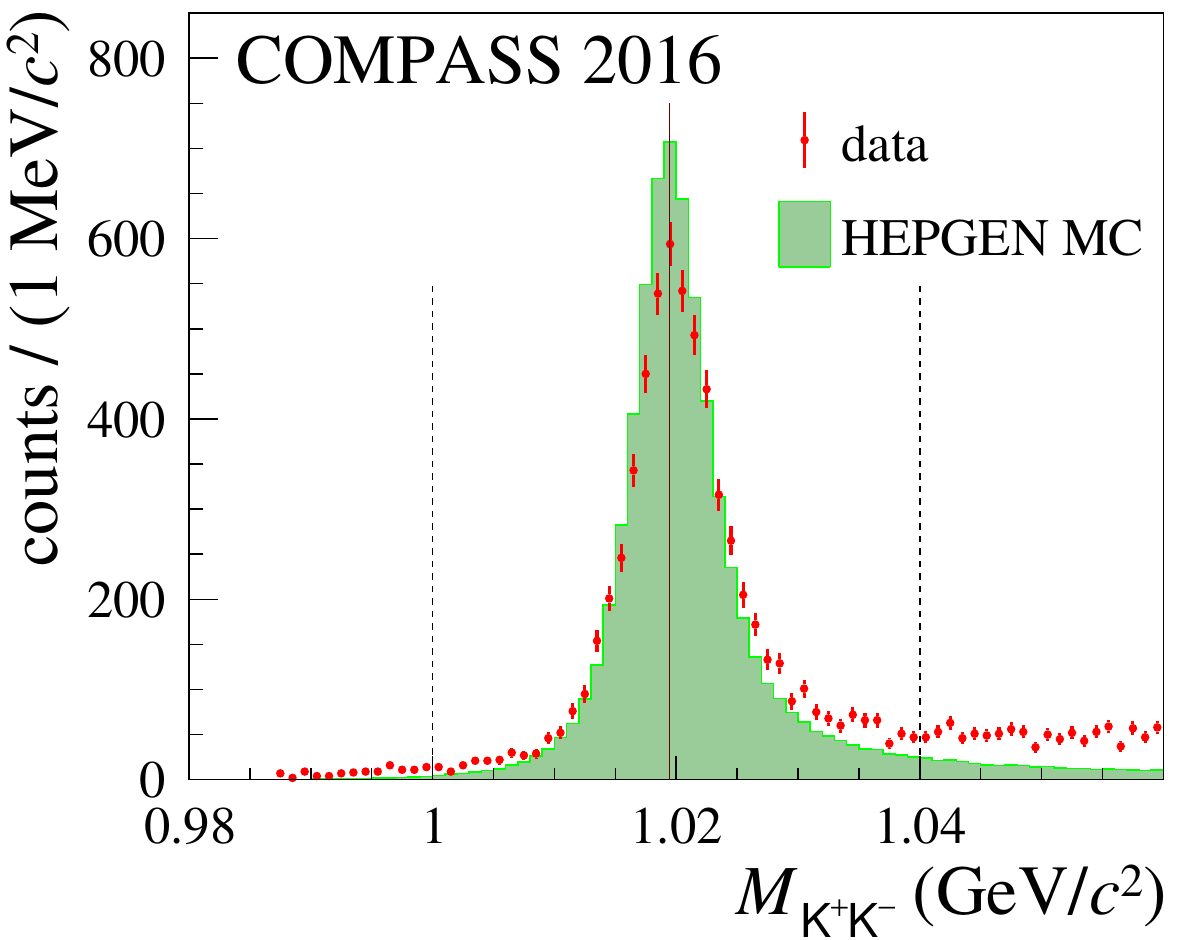}
  \caption{
  Invariant-mass distribution of oppositely charged kaon candidates after the
  exclusivity selection. The data are compared with the reconstructed HEPGEN
  Monte Carlo simulation for exclusive $\Pphi\to \PK^+\PK^-$ production
  normalised to the experimental event yield. The dashed vertical lines indicate
  the invariant-mass interval used in the analysis.}
    \label{fig:mkk}
\end{figure}

The selected $\PK^+\PK^-$ invariant-mass distribution is shown in
Fig.~\ref{fig:mkk}. A clear peak is observed around the nominal $\Pphi$-meson
mass.  The invariant-mass window around the nominal $\Pphi$ mass selects the
$\PK^+\PK^-$ decay channel and suppresses non-resonant hadron-pair
production. The Monte Carlo (MC) simulation of exclusive $\PK^+\PK^-$ decay channel is done
using the HEPGEN~\cite{Sandacz:2012at} generator.  The reconstructed MC events
describe the peak region reasonably well, while residual non-resonant
contributions are visible mainly outside the signal window.

The exclusivity of the reaction is imposed through the missing energy,
$E_{\rm  miss}=(M_X^2-M_{\Pp}^2)/(2M_{\Pp})$, where $M_X$ is the missing mass of the
undetected recoil system. For an exclusive event, $E_{\rm miss}$ is expected to
be close to zero. The signal region is defined by $-2.5$~GeV$<E_{\rm  miss}<2.5$~GeV.

After all selection criteria are applied, the sample contains 6406 events with
mean kinematic values $\langle Q^2 \rangle = 1.90~(\mathrm{GeV}/c)^2$, $\langle
W \rangle = 9.18~\mathrm{GeV}/c^2$, $\langle \PTtphi \rangle =
0.17~(\mathrm{GeV}/c)^2$ and $\langle\epsilon\rangle = 0.89$.

\begin{figure}[t]
  \centering
  \includegraphics[width=0.55\linewidth]{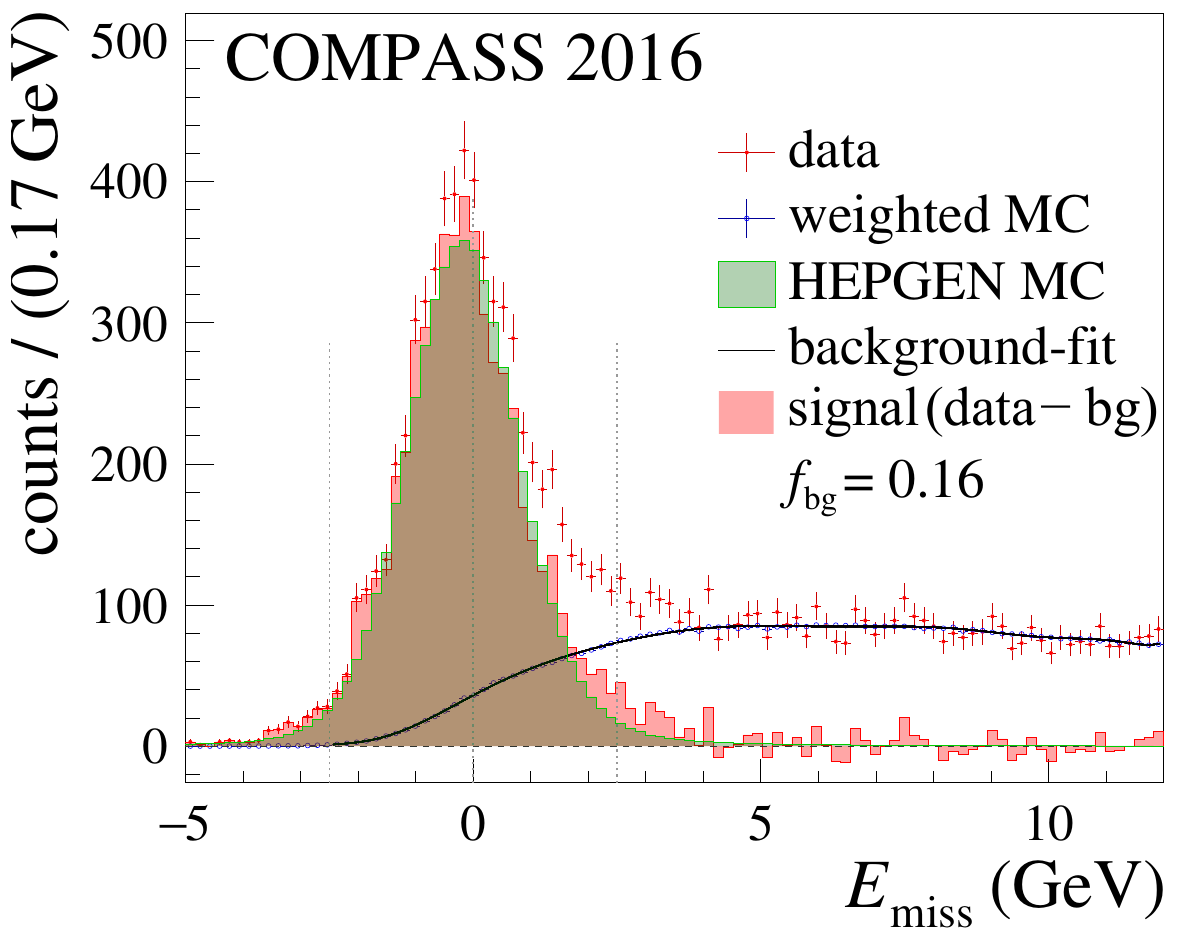}
  \caption{
  Missing-energy distribution for the selected data sample compared with the
  signal-plus-background description. The residual SIDIS background is estimated
  from a reweighted and normalised LEPTO sample after rejection of
  generator-level $\Pphi\to \PK^+\PK^-$ events. The signal region is defined by
  $-2.5$~GeV$<E_{\rm miss}<2.5$~GeV. The integrated background fraction $f_{bg}$
  is about 16\%. The brown color in the front arises from the superposition of
  the light-red signal (data-bg) and the light-green (HEPGEN MC) histograms.}
  \label{fig:emiss_bg}
\end{figure}

The residual background is mainly due to semi-inclusive production (SIDIS) of
oppositely charged particle pairs that satisfy the exclusive-event topology. Its
contribution is estimated from the $E_{\rm miss}$ distribution using a
data-driven procedure constrained by a LEPTO Monte Carlo sample. The exclusive
signal produces a narrow peak around $E_{\rm miss}=0.0$~GeV, while the
SIDIS-like background gives a broad distribution extending to positive $E_{\rm
  miss}$ values.  Although inclusive $\Pphi$ production contributes to the SIDIS
background, its production rate in the quasi-exclusive region is not adequately
reproduced by the untuned LEPTO simulation. Therefore, using generator-level
information, events with a $\Pphi$ decaying to $\PK^+\PK^-$ are rejected when
constructing the background sample.

The simulated background distribution is further corrected using a two-step
data-driven reweighting procedure, defined extending the similar concepts used
in $\Prho^{0}$ and $\Pomega$ analyses~\cite{COMPASS:2022xig,COMPASS:2020zre}.
Figure~\ref{fig:emiss_bg} shows the resulting background estimate. The
integrated background fraction is approximately 16 \%. Further details of the
procedure are provided in the Supplemental Material~\cite{supplemental}.

The 23 SDMEs are extracted using an unbinned maximum-likelihood fit to the
three-dimensional angular distribution in $\angPhi$, $\angphi$, and
$\cos\angTheta$, following the procedure described in
Ref.~\cite{COMPASS:2022xig,COMPASS:2020zre}. For a set of SDMEs $\mathcal{R}$,
the following negative log-likelihood function is built
\begin{equation}
-\ln L(\mathcal{R}) =
-\sum_{i=1}^{N}
\ln\frac{\mathcal{W}^{U+L}(\mathcal{R};\Omega_i)}
{\widetilde{\mathcal{N}}(\mathcal{R})},
\end{equation}
where $\Omega_i=(\angPhi_i,\angphi_i,\cos\angTheta_i)$ and $N$ is the number of
selected events. The normalisation factor is evaluated using reconstructed
HEPGEN Monte Carlo events:
\begin{equation}
\widetilde{\mathcal{N}}(\mathcal{R}) =
\sum_{j=1}^{N_{\rm MC}}
\mathcal{W}^{U+L}(\mathcal{R};\Omega_j).
\end{equation}
The Monte Carlo events are generated with an isotropic $\Pphi\to \PK^+\PK^-$
decay and are processed through the GEANT4~\cite{GEANT4:2002zbu} detector
simulation, reconstruction, and event selection, thereby accounting for the
non-uniform experimental acceptance.

To account for the residual SIDIS background, the background-corrected SDMEs
$\mathcal{R}_{\rm sig}$ are determined by minimizing
\small
\begin{equation}
-\ln L(\mathcal{R}_{\rm sig}) =
-\sum_{i=1}^{N}
\ln\left[
\frac{
(1-f_{\rm bg})\mathcal{W}^{U+L}(\mathcal{R}_{\rm sig};\Omega_i)
+f_{\rm bg}\mathcal{W}^{U+L}(\mathcal{R}_{\rm bg};\Omega_i)
}{
\widetilde{\mathcal{N}}(\mathcal{R}_{\rm sig},\mathcal{R}_{\rm bg})
}
\right],
\end{equation}
\normalsize
where $f_{\rm bg}$ is the estimated background fraction and $\mathcal{R}_{\rm
  bg}$ denotes the background SDMEs. The normalisation factor is
\small
\begin{equation}
\widetilde{\mathcal{N}}(\mathcal{R}_{\rm sig},\mathcal{R}_{\rm bg}) =
\sum_{j=1}^{N_{\rm MC}}
\left[
(1-f_{\rm bg})\mathcal{W}^{U+L}(\mathcal{R}_{\rm sig};\Omega_j)
+f_{\rm bg}\mathcal{W}^{U+L}(\mathcal{R}_{\rm bg};\Omega_j)
\right].
\end{equation}
\normalsize

Prior, the background SDMEs $\mathcal{R}_{\rm bg}$ are determined using a
data-driven SIDIS side-band method. The angular distribution of the background
is extracted from the region $3<E_{\rm miss}<6$~GeV, using an extended
$M_{\PK^+\PK^-}$ interval to improve statistical precision.

Several sources of systematic uncertainty were investigated. The residual
sensitivity to the background subtraction was evaluated by comparing the SDMEs
extracted in the nominal signal range, with those obtained in the restricted
range, $-2.5~{\rm GeV}<E_{\rm miss}<0.0$~{\rm GeV}, considering
$\mathcal{R}_{\rm bg}$ determined previously but a background fraction reduced
to approximately 6\%. The corresponding systematic uncertainty was estimated as
half the difference between the SDMEs obtained in the two ranges.

Additional systematic contributions were evaluated from the comparison of
results obtained independently with the $\Pmu^+$ and $\Pmu^-$ beams, the choice
of background angular model, and the uncertainty in the estimated background
fraction. The individual contributions were added in quadrature to obtain the
total systematic uncertainty.

The overall background-correction procedure was further validated by studying
the extracted SDMEs for cumulative $E_{\rm miss}$ intervals and using the CAMERA
recoil-proton detector to obtain a sample with substantially reduced
non-exclusive background. The SDMEs extracted from different samples were found
to be compatible with the nominal results.  Further details are provided in
Ref.~\cite{supplemental}.

\begin{figure}[t]
\centering
\includegraphics[width=0.8\linewidth]{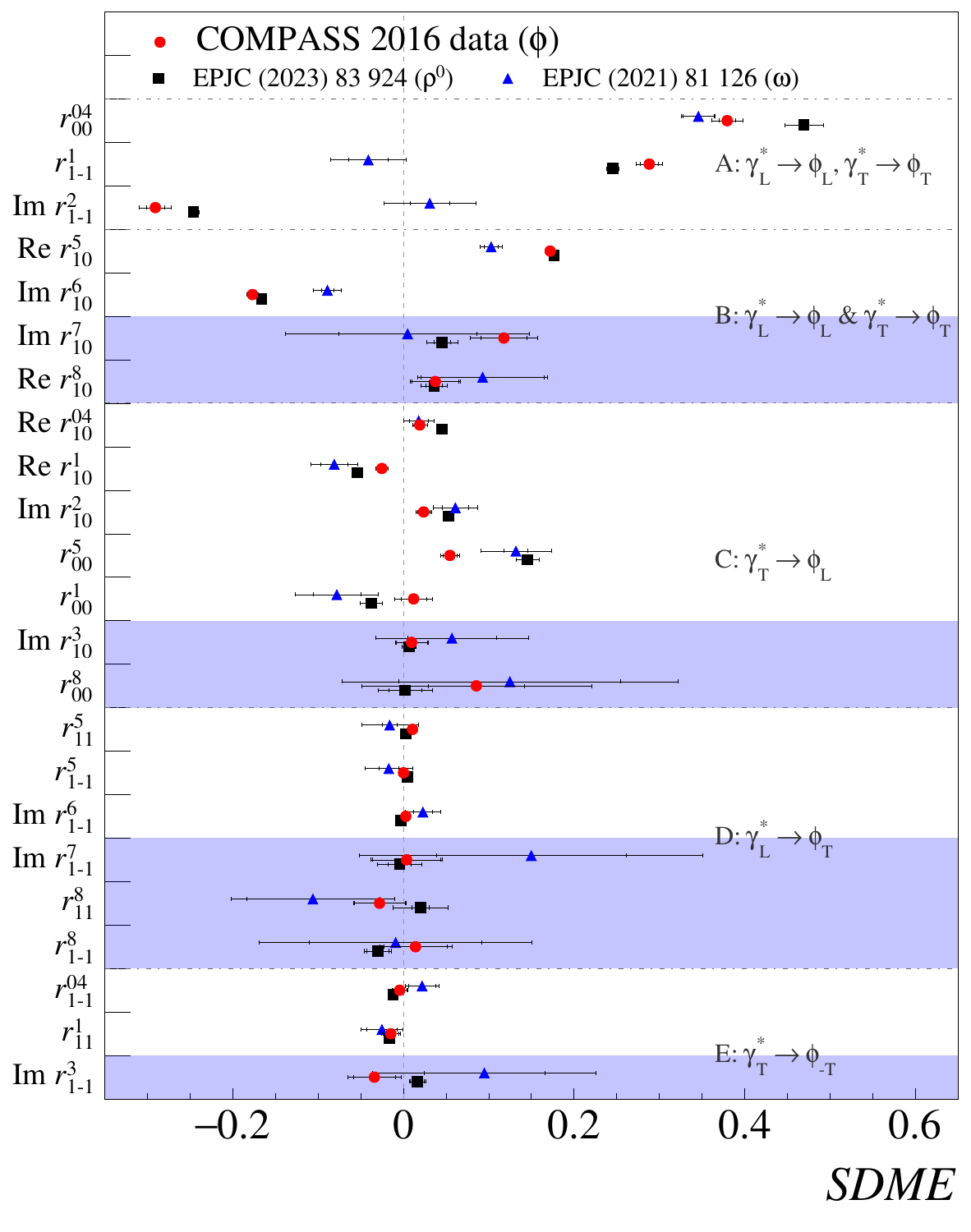}
\caption{Comparison of SDMEs measured in exclusive $\Pphi$, $\Prho^0$, and
  $\Pomega$ muoproduction at COMPASS. The SDMEs are grouped according to their
  dominant helicity transitions. For the $\Pphi$ results, inner and outer error
  bars represent statistical and total uncertainties, respectively. The
  $\Prho^0$ and $\Pomega$ results are taken from
  Refs.~\cite{COMPASS:2022xig,COMPASS:2020zre}. The mean values of $Q^2$ are
  approximately 1.90, 2.40, and 2.13~$(\mathrm{GeV}/c)^2$, respectively, while
  the corresponding mean values of $W$ are 9.18, 9.9, and 7.6~GeV/$c^2$.}
\label{fig:sdme_rho_omega}
\end{figure}

The 23 SDMEs extracted from the COMPASS 2016 data are shown in
Fig.~\ref{fig:sdme_rho_omega}, together with the published COMPASS results for
exclusive $\Prho^0$ and $\Pomega$
muoproduction~\cite{COMPASS:2022xig,COMPASS:2020zre}. The SDMEs are grouped
according to their dominant helicity transitions. The inner error bars indicate
statistical uncertainties, while the outer error bars represent total
uncertainties given by the quadratic sum of the statistical and systematic
uncertainities. The numerical values of all 23 SDMEs together with their
statistical and systematic uncertainties, are provided in the
HEPdata~\cite{HEPData}.

The measured SDMEs exhibit a clear hierarchy, with the largest observed values
associated with helicity-conserving transitions. The class-A elements reflect
the dominant contributions of longitudinal $\Pgamma_L^*\to\Pphi_L$ and
transverse $\Pgamma_T^*\to\Pphi_T$ transitions, while class-B elements reveal
interference between the amplitudes for these transitions. Helicity-flip SDMEs
in classes C, D and E are sensitive to $\Pgamma_T^*\to\Pphi_L$,
$\Pgamma_L^*\to\Pphi_T$, $\Pgamma_{-T}^*\to\Pphi_T$ transitions,
respectively. They are expected to be compatible with zero under the SCHC
hypothesis. However, several class-C SDMEs show significant deviations from
zero. In particular,
\small
\begin{equation}
r^5_{00}=0.057\pm0.008\pm0.007 
\end{equation}
\normalsize
differs from zero by approximately five standard deviations (hereafter in the
text, the first quoted uncertainties are the statistical and the second are
systematic ones). Deviations from zero of about three standard deviations are
also observed for $\mathrm{Re}\,r^1_{10}$ and $\mathrm{Im}\,r^2_{10}$, providing
further evidence for violation of SCHC. Most class-D and class-E SDMEs remain
compatible with zero within uncertainties, indicating that the corresponding
helicity-flip contributions are small. A similar pattern for SDMEs was
previously observed in exclusive $\Prho^0$ and $\Pomega$ meson production at
COMPASS~\cite{COMPASS:2022xig, COMPASS:2020zre}. The quantification of SCHC and
NPE violations for this measurement is discussed below:
\begin{enumerate}
\item Tests of SCHC for class-A and -B SDMEs are given by the measurements of 
\small
\begin{align}
r^1_{1-1} + \mathrm{Im}\,r^2_{1-1}&= 
-0.003\pm0.014\pm0.019, \\ \nonumber
\mathrm{Re}\,r^5_{10} + \mathrm{Im}\,r^6_{10} &=
-0.006\pm0.006\pm0.008,\\ \nonumber
\mathrm{Im}\,r^7_{10}-\mathrm{Re}\,r^8_{10} &=
0.090\pm0.040\pm0.031. \nonumber
\end{align}
\normalsize
These quantities are related to interference of helicity flip amplitudes with
helicity conserving amplitudes and are expected to be zero under the SCHC
hypothesis. The measured values are found to be compatible with zero within
uncertainties.

\item The relative strengths of helicity-flip amplitudes are quantified by the
  ratios $\tau_{01}$, $\tau_{10}$, and $\tau_{1-1}$ of the helicity flip
  amplitudes corresponding to the $\Pgamma_T^*\to\Pphi_L$,
  $\Pgamma_L^*\to\Pphi_T$, and $\Pgamma_{-T}^*\to\Pphi_T$ transitions, to the
  square root of the sum of all amplitudes squared~\cite{supplemental}. The
  measured values
\small
\begin{align}
\tau_{01} &= 0.124\pm0.053\pm0.116,\\ \nonumber
\tau_{10} &= 0.013\pm0.022\pm0.007,\\  \nonumber
\tau_{1-1} &= 0.039\pm0.029\pm0.023.  \nonumber
\end{align}
\normalsize
are consistent with relatively small helicity-flip amplitudes compared to the
dominant contributions.

\item The contributions from UPE are investigated using the combinations:
\small
\begin{align}
&u_1 = 1- r^{04}_{00} + 2 r^{04}_{1-1} 
- 2 r^{1}_{11}  - 2 r^{1}_{1-1}= 0.047\pm0.029\pm0.032,\nonumber\\
&u_2 = r^5_{11} + r^5_{1-1} = 0.011\pm0.006\pm0.002,\\
&u_3 = r^8_{11} + r^8_{1-1} = -0.014\pm0.051\pm0.022 \nonumber.
\end{align}
\normalsize
All three are compatible with zero within uncertainties, indicating small UPE
contributions.

\item The NPE-to-UPE asymmetry of the transverse cross section for the
  transition $\Pgamma_T^*\to\Pphi_T$ is quantified by:
\small
\begin{align}
P &\approx (2 r^{1}_{1-1}) /  (1- r^{04}_{00}  - 2 r^{04}_{1-1})=0.935\pm0.040\pm0.044.
\end{align}
\normalsize
It is consistent with unity, confirming the dominance of natural-parity exchange
in the transverse amplitudes.

\item Under the SCHC approximation, the longitudinal-to-transverse cross-section
  ratio is estimated as
\small
\begin{equation}
    R'= r^{04}_{00} / (\epsilon (1-r^{04}_{00})) =  0.674\pm0.027\pm0.046.
\end{equation}
\normalsize
The value below unity indicates a sizeable transverse contribution at the
moderate photon virtualities covered by COMPASS. Given the observed SCHC
violation, $R'$ should be regarded as an approximate estimate.
\end{enumerate}

The comparison with previous COMPASS measurements reveals pronounced differences
between vector mesons. For exclusive $\Prho^0$ production, COMPASS obtained
$u_1=0.047\pm0.010\pm0.029$ and
$P=0.887\pm0.016\pm0.029$~\cite{COMPASS:2022xig}, compatible with the present
$\Pphi$ results. In contrast, exclusive $\Pomega$ production exhibits
substantially larger UPE contributions, with $u_1=0.830\pm0.073\pm0.049$ and
$P=-0.007\pm0.076\pm0.125$~\cite{COMPASS:2020zre}. This observation can be
qualitatively explained by the role of the pion-pole exchange mechanism in the
$\Pomega$ production and its suppression in the $\Pphi$
channel~\cite{Goloskokov:2014ika}. While the $\Pomega$ channel exhibits markedly
different behaviour, the present precision does not establish a significant
difference in UPE contributions between $\Prho^0$ and $\Pphi$ production.

The deviations of the class-C SDMEs from zero are less pronounced for the
$\Pphi$ meson, e.g.  $r^5_{00}=0.146\pm0.003\pm0.013$ ($\Prho^0$), and
$r^5_{00}=0.132\pm0.014\pm0.040$ ($\Pomega$).  The sensitivity of class-C SDMEs
to helicity-flip transitions arises primarily from interference between the
dominant helicity-conserving amplitudes and the relatively small amplitude for
the transition $\Pgamma_T^*\to\Pphi_L$.  Within the handbag approach, this last
transition may receive contributions involving transversity GPDs coupled to
twist-3 vector-meson wave functions~\cite{Goloskokov:2013mba}. The present
results provide experimental constraints relevant to such mechanisms, although
the quantification of the contributions of individual GPDs is model-dependent.

Preliminary $\Pphi$ SDME results from HERMES at lower energies were consistent
with approximate SCHC and showed no significant UPE
contributions~\cite{Augustyniak:2008gd}.  At substantially higher energies, H1
and ZEUS investigated the helicity structure and longitudinal-to-transverse
cross-section ratio in exclusive $\Pphi$
electroproduction~\cite{H1:2009cml,ZEUS:2005bhf}. Both measured 15
unpolarised SDMEs with the same conclusions for approximate SCHC and no
significant UPE.  The COMPASS measurement complements these studies at
intermediate energies, providing for the first time the complete set of 23
SDMEs, including the eight beam-polarisation-dependent elements.

The present measurement complements the set of COMPASS SDME studies of exclusive
$\Prho^0$ and $\Pomega$ production under comparable experimental conditions. The
differences in UPE and SCHC-violation contributions among these channels
highlight the role of meson flavour structure and exchange mechanisms.
The complete set of 23 SDMEs provides new experimental constraints on the
helicity dynamics of exclusive vector-meson production and its theoretical
description.

\section*{Acknowledgments}
We gratefully acknowledge the support of the CERN management and staff and the
skill and effort of the technicians of our collaborating institutes.

\bibliographystyle{unsrt}
\bibliography{SDMEphi_biblioBibTeX}{}

\end{document}